\documentclass[prl,twocolumn,superscriptaddress,preprintnumbers,nofootinbib,floatfix]{revtex4-2}
\usepackage{epsfig}
\usepackage{graphicx,physymb}
\usepackage{hyphenat}
\usepackage{amsmath}
\usepackage{comment}
\usepackage{amssymb}
\usepackage{mathtools}
\usepackage{mathrsfs}
\usepackage{slashed}
\usepackage{epstopdf}
\usepackage{xcolor}
\usepackage{braket}
\usepackage{booktabs}
\definecolor{lcolor}{rgb}{0.,0.0,0.}
\definecolor{citcolor}{rgb}{0,0.,0.5}
\usepackage[breaklinks,colorlinks,urlcolor=blue,citecolor=blue,linkcolor=blue]{hyperref}
\usepackage{multirow}
\usepackage{ltablex}
\usepackage{soul}
\usepackage[utf8]{inputenc}
\usepackage[T1]{fontenc}
\usepackage{latexsym}
\usepackage[normalem]{ulem}
\newcommand{\beq}{\begin{eqnarray}}
\newcommand{\eeq}{\end{eqnarray}}

\newcommand{\bem}{\begin{multline}}
\newcommand{\eem}{\end{multline}}
\newcommand{\beg}{\begin{gather}}
\newcommand{\eeg}{\end{gather}}

\newcommand{\nn}{\nonumber\\}

\newcommand{\ben}{\begin{eqnarray*}}
\newcommand{\een}{\end{eqnarray*}}

\newcommand{\secn}[1]{Section~1}
\newcommand{\appn}[1]{Appendix~1}

\long\def\comment#1{ }

\def\and{\quad\text{and}\quad}

\def\0{{\boldsymbol 0}}

\def\0{{\boldsymbol 0}}

\def\max{{\rm max}}

\begin{document}

\title{Collective energy transport in the Schwinger model from tensor networks}

\author{Jo\~{a}o Barata}
\affiliation{Physics Division, Brookhaven National Laboratory, Upton, New York 11973, USA}

\author{Swagato Mukherjee}
\affiliation{Physics Division, Brookhaven National Laboratory, Upton, New York 11973, USA}

\author{Andrey V. Sadofyev}
\affiliation{Department of Physics, University of the Basque Country UPV/EHU, P.O. Box 644, 48080 Bilbao, Spain}
\affiliation{EHU Quantum Center, University of the Basque Country UPV/EHU, P.O. Box 644, 48080 Bilbao, Spain}
\affiliation{IKERBASQUE, Basque Foundation for Science, Plaza Euskadi 5, 48009 Bilbao, Spain}

\author{Curtis Zhou}
\email{curtiszhou@outlook.com}
\affiliation{Department of Physics and Astronomy, University of California, Los Angeles, CA 90095, USA}

\begin{abstract}
We investigate the real-time propagation of energy following localized perturbations of the vacuum in the massless one flavor Schwinger model using matrix product states. Combined with analytical predictions from bosonization, we study how microscopic current excitations build the collective stress response. At finite gauge coupling, the continuum extrapolated energy flux agrees with the contribution of two Schwinger bosons, with mass dependent dispersion producing increasing departures from the conformal prediction at larger propagation distances. As the coupling decreases, the response approaches the conformal stress kernel encoded by the Polyakov action, which admits a description through exchange of a collective scalar associated with the trace anomaly. We further probe the relation between current and stress excitations by applying two ordered current pulses and measuring the induced energy flux. The resulting mixed response depends on the momentum sharing between the pulses, with characteristic frequencies and relative amplitudes consistent with the bosonized prediction. These results provide a novel real-time test of the relation between current bosonization and collective energy transport in a gauge theory.
\end{abstract}

\maketitle

\section{Introduction}
The propagation of energy after a localized perturbation of the vacuum probes the relation between microscopic excitations and collective dynamics in a quantum field theory. Currents and energy flux provide complementary information about this propagation, since their operator structure determines which excitations contribute to the measured signal. A controlled setting in which these operators admit both microscopic and collective descriptions allows us to investigate how collective energy transport is built from the underlying quantum degrees of freedom.

Although such questions lie at the heart of studies of QCD under extreme conditions, pursued experimentally through relativistic heavy-ion collisions~\cite{Busza:2018rrf} and theoretically through investigations of non-equilibrium dynamics and the emergence of collective behavior~\cite{Berges:2020fwq}, a first principles understanding of the microscopic excitations underlying the transport of energy and other conserved charges remains incomplete, particularly at strong coupling. The one-flavor Schwinger model, quantum electrodynamics in $1+1$ dimensions \cite{Schwinger:1962tn,Schwinger:1962tp}, offers a controlled setting in which to investigate this connection in a gauge theory. This theory, and its massive and multiflavor extensions~\cite{Coleman:1974bu,Coleman:1975pw,Coleman:1976uz,Witten:1983ar,Gepner:1984au,Hetrick:1995wq}, have been extensively studied over the past six decades, see e.g.~\cite{Brown:1963nc,Lowenstein:1971fc,Casher:1974vf,Manton:1985jm,Wolf:1985zpb,Hetrick:1988yg,Link:1990bc,Sachs:1991en,Smilga:1992hx,Durr:1996im,Azakov:2005qn,Cuomo:2026kmy,Rogerson:2026jjt,Dempsey:2023gib,Itou:2024psm,Banuls:2016gid}. For vanishing fermion mass, its gauge-invariant dynamics can be bosonized in terms of a pseudoscalar field $\chi$, the Schwinger boson, with the dynamically generated mass $m_\chi=g/\sqrt{\pi}$, dependent on the gauge field coupling $g$. The vector and axial currents are linear in derivatives of $\chi$, while the stress-energy tensor is quadratic. Current and stress measurements consequently probe different intermediate-state structures within the same theory. In particular, the vacuum stress correlator involves correlated pairs of Schwinger bosons, even though the current correlator couples directly to the single-boson excitation.

\begin{figure*}
    \centering
    \includegraphics[width=0.9\textwidth]{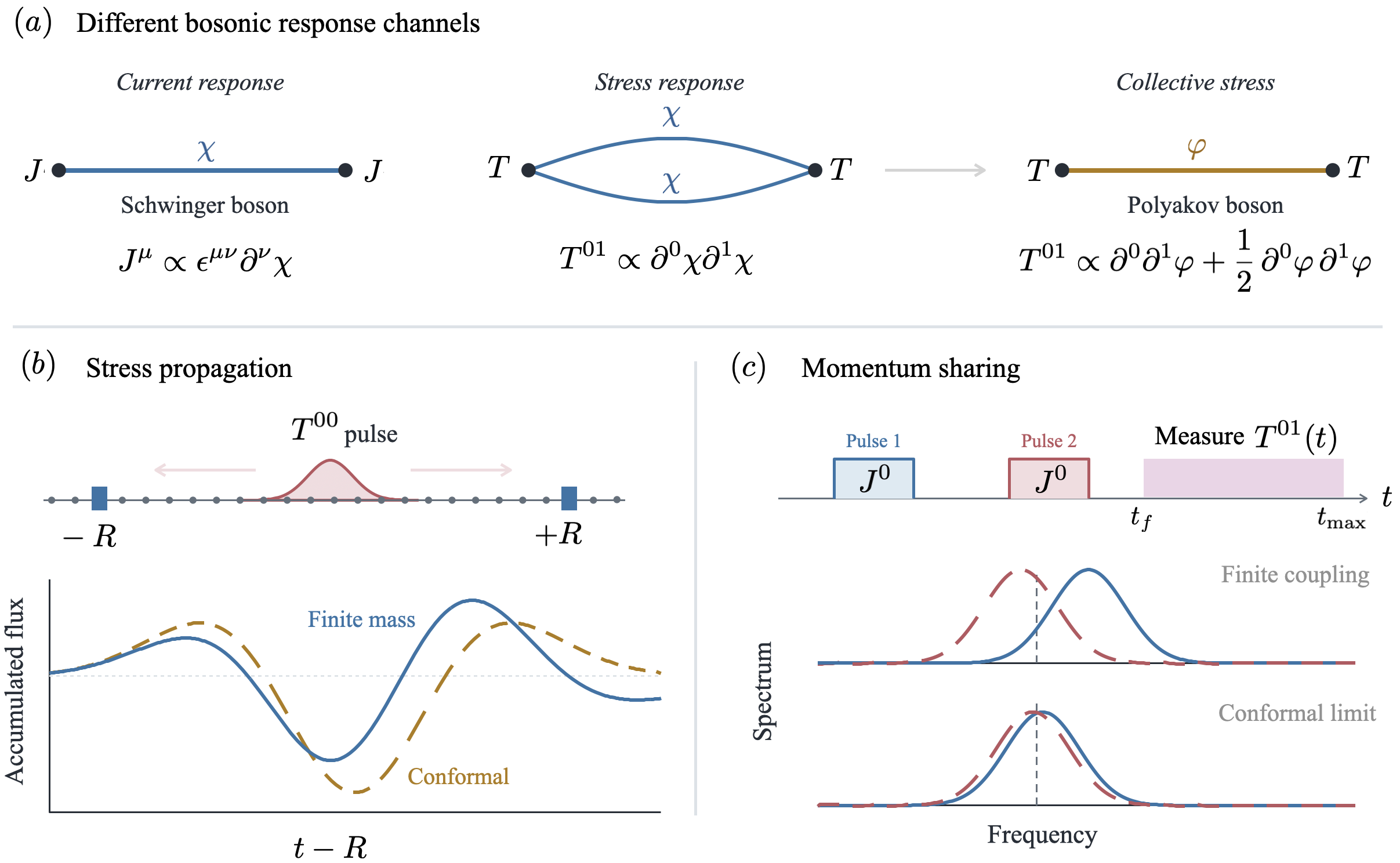}
    \caption{Response channels and real-time probes in the massless
Schwinger model. $(a)$ The current is linear in the Schwinger field $\chi$ and
couples to a single boson, whereas the quadratic stress tensor
probes two boson intermediate states. As $g\to0$, the stress
correlator reproduces the conformal kernel, which also admits
a representation through exchange of the collective scalar
$\varphi$ associated with the trace anomaly.
$(b)$ A localized energy density pulse generates outgoing
energy flux measured by detectors at $\pm R$.
The accumulated signed flux, shown against retarded time
$t-R$, tests the mass dependent deformation of the conformal
waveform. $(c)$ Two time ordered charge density pulses induce a mixed
energy flux response. Different momentum-sharing configurations at the same total momentum produce distinct dominant frequencies at finite coupling, which coincide in the conformal limit.
}
\label{fig:cartoon}
\end{figure*}

In the conformal limit, $g\to 0$, the stress channel also admits a collective scalar description associated with the trace anomaly \cite{Polyakov:1981rd,Blaschke:2014ioa,Mottola:2026emf}. The nonlocal Polyakov effective action \cite{Polyakov:1981rd} can be represented locally using a scalar field $\varphi$, whose propagation encodes the conformal stress tensor correlations. This field has a physical collective interpretation: the anomalous stress tensor commutators supply its operator realization in terms of coherent fermion-pair excitations, see \cite{Bertlmann:2000da,Blaschke:2014ioa,Mottola:2026emf} and references therein. The conformal stress two-point function can then be represented by tree-level exchange of $\varphi$. Current algebra and the Sugawara construction \cite{Coleman:1969zi} connect this description to the bilinear stress operator of ordinary current bosonization, and as \(g\to0\), the correlated two-\(\chi\) contribution reproduces the same conformal stress kernel. The pseudoscalar current field and the scalar collective stress field thus provide distinct organizations of observables in the same microscopic theory, as summarized in
Fig.~\ref{fig:cartoon} $(a)$.

This connection, valid in the conformal limit, thus motivates exploring its direct observation via real-time energy propagation as the Schwinger scale is resolved. At finite gauge coupling, the vacuum stress spectrum has a two-boson threshold, and the resulting energy-flux signal acquires mass dependent dispersion. The conformal kernel supplies a definite prediction for the propagation of a localized stress disturbance, while the massive bosonized theory determines its finite coupling deformation. Comparing these predictions with microscopic evolution requires matching the applied source and measured operator, including their normalization and spacetime profiles. The waveform and its dependence on propagation distance then reveal how the dynamically generated mass modifies the conformal response; the pulse geometry and the expected deformation of the accumulated flux are illustrated in Fig.~\ref{fig:cartoon} $(b)$.

Mixed current-current-stress measurements provide additional information about this connection. Applying two ordered current pulses and measuring the subsequent energy flux accesses a causal three-point correlator in which the incoming momenta can be controlled separately. Figure~\ref{fig:cartoon} $(c)$ illustrates this by selecting different momentum pulses, at the same total momentum, producing distinct dominant frequencies at finite coupling, which coincide in the conformal limit. This resolves momentum sharing information integrated over in the stress two-point function and probes the quadratic relation between currents and energy flux. After finite pulses, the induced current modes can contribute to both the sum and difference of frequencies of the stress response, with their weights determined by the stress vertex. Their momentum and mass dependence therefore supplies a dynamical probe of how current excitations build the collective energy signal.

In this work we investigate these real-time observables through quenches in the Schwinger model
using matrix product state (MPS) based simulations, which are confronted with bosonization predictions. Starting from the theory's ground state, we apply a weak localized energy density pulse and measure the outgoing flux, see e.g.~\cite{Buyens:2013yza,Pichler:2015yqa,Buyens:2016hhu,Janik:2025bbz,Florio:2025hoc,Barata:2026aoq,Barata:2024apg,Barata:2025jhd} for similar setups. Refining the lattice at fixed physical coupling and source/detector geometry, we find close agreement between the continuum-extrapolated response and the massive two (Schwinger) boson prediction. Its departure from the conformal waveform increases with propagation distance and is accounted for by the Schwinger mass. Separately, decreasing the coupling at fixed lattice spacing and geometry approaches the Polyakov channel prediction. We then examine the mixed current-current-stress correlator for different incoming momentum configurations at the same total momentum, derive its frequency structure, and compare it with the measured post-pulse spectra. Together, these calculations test how the Schwinger mass modifies the conformal energy-flux response and how the quadratic relation between currents and the stress tensor determines the momentum dependence of the mixed response. The stress measurement probes the two-boson contribution integrated over momentum sharing, while the ordered current pulses resolve how specific pairs of current excitations contribute to energy transport.

The paper is organized as follows. Section~\ref{sec:theory} presents the bosonized description of the stress and mixed current-current-stress responses, which allows us to construct the predictions for real-time energy transport discussed in Section~\ref{sec:pulses}. Section~\ref{sec:numerical-setup} describes the lattice formulation, the source and measurement protocols, as well as the continuum extrapolation of the stress response, its approach to the conformal prediction at decreasing coupling, and the momentum dependence of the mixed response. We conclude with a discussion of the main findings and future prospects in Section~\ref{sec:conclusion}.

\section{Bosonization and real-time energy transport}
\label{sec:theory}

The microscopic action of the one flavor massless fermion
Schwinger model is
\begin{align}
S
=
\int d^2x\,
\left[
-\frac14 F_{\mu\nu}F^{\mu\nu}
+
i\, \bar\psi \gamma^\mu
\left(\partial_\mu+igA_\mu\right)\psi
\right].
\label{eq:schwinger-action}
\end{align}
Integrating out the gauge field, ordinary bosonization
gives the canonically normalized quadratic action
\cite{Schwinger:1962tn,Schwinger:1962tp},
\begin{align}
S_\chi
=
\frac12\int d^2x\,
\left[
\partial_\mu\chi\,\partial^\mu\chi
-
m_\chi^2\chi^2
\right],
\label{eq:bosonized-action}
\end{align}
where $\chi$ is the field of the Schwinger boson, while the current
is given by
\begin{align}
J^\mu
\equiv \bar \psi \gamma^\mu \psi=
\frac{1}{\sqrt{\pi}}
\epsilon^{\mu\nu}\partial_\nu\chi\,.
\label{eq:current-dictionary}
\end{align}
The current is linear in $\chi$ and creates a single
boson, so that the retarded correlator of two currents has a
single-boson pole,
\begin{align}
G_R^{\mu\nu}
=
\frac{1}{\pi}
\frac{P^{\mu\nu}}{k^2-m_\chi^2}\,,
\label{eq:current-kernel}
\end{align}
where $P^{\mu\nu}=k^\mu k^\nu-\eta^{\mu\nu}k^2$
and one assumes $\omega\to\omega+i0$ in all retarded two-point functions. Momentum-space correlators are given here and below up to local
contact terms. As a result, for massless fermions, the spectrum is purely bosonic, with the Schwinger boson characterizing all states.

The other two-point correlator of interest is the stress tensor, and in the
conformal limit, $g\to0$, the retarded correlator of two stress
tensors is fixed by the trace (or scale) anomaly,
$T^\mu_\mu=\frac{c}{24\pi}R$, with the central charge $c=1$, and
reads
\begin{align}
G_{R}^{\mu\nu,\alpha\beta}
=
\frac{c}{12\pi}
\frac{P^{\mu\nu}P^{\alpha\beta}}{k^2}\,.
\label{eq:conformal-stress-kernel}
\end{align}
The trace anomaly can be encoded in the nonlocal Polyakov action
\cite{Polyakov:1981rd}, which generates the stress correlators of
the conformal theory
\begin{align}
\Gamma_{\rm P}[g]
=
\frac{c}{96\pi}
\int d^2x\,\sqrt{-g}\,
R\,\frac{1}{\Box}R\,.
\label{eq:polyakov-action}
\end{align}
Exactly as the chiral anomaly leads to the Schwinger boson, the
pole of the trace anomaly action can be localized by a scalar
field \cite{Blaschke:2014ioa,Mottola:2026emf}
\begin{align}
S_\varphi
=
-\frac{c}{48\pi}
\int d^2x\,\sqrt{-g}\,
\left[
\frac12\varphi\Box\varphi+R\varphi
\right],
\label{eq:localized-polyakov}
\end{align}
which reduces to Eq.~\eqref{eq:polyakov-action} once $\varphi$ is
integrated out. Expanding around flat space, the stress tensor
becomes
\begin{align}
T^{\mu\nu}
&=
\frac{c}{24\pi}
\Big[
\left(\partial^\mu\partial^\nu-\eta^{\mu\nu}\Box\right)\varphi
+\frac12\,\partial^\mu\varphi\,\partial^\nu\varphi
\nn 
&-\frac14\,\eta^{\mu\nu}\partial_\lambda\varphi\,\partial^\lambda\varphi
\Big],
\label{eq:collective-stress}
\end{align}
linear in $\varphi$ at leading order as the current is linear in
$\chi$. Thus, tree level exchange of
$\varphi$ between two stress tensors reproduces
Eq.~\eqref{eq:conformal-stress-kernel}, and the same holds for the
correlators of any number of stress tensors, which are generated
by tree diagrams of $\varphi$ \cite{Blaschke:2014ioa}. 

The two anomalies thus lead to two bosonizations of the same theory: the chiral anomaly to the pseudoscalar $\chi$, in which the current
is linear and which carries the current channel, and the trace
anomaly to the scalar $\varphi$, in which the stress tensor is
linear and which is complete for the stress channel. In both, the
boson is a propagating collective field composed of fermion
pairs: the two-fermion intermediate states of the current
correlator are the single-$\chi$ states, and those of the stress
correlator the single-$\varphi$ states \cite{Blaschke:2014ioa}.

For massless fermions in $1+1$ dimensions, the gauge-invariant fermionic stress tensor is bilinear in the current, the Sugawara--Sommerfield form \cite{Sugawara:1967rw,Sommerfield:1968pk,Coleman:1969zi,Bos:1986jt}, and the total stress tensor reads
\begin{align}
T^{\mu\nu}
=
\frac{\pi}{2}:
\left[
\{J^\mu,J^\nu\}
-\eta^{\mu\nu}J_\alpha J^\alpha
\right]:
+\frac12\,\eta^{\mu\nu}:E^2:\,,
\label{eq:sugawara-stress}
\end{align}
where $E=F_{01}$, the last term is the Maxwell contribution, and
the colons denote vacuum-subtracted composite operators.
At finite $g$, the fermionic part exchanges energy and momentum
with the gauge field and is not separately conserved. Using the
current dictionary and Gauss's law, which expresses $E$ through
$\chi$ so that $:E^2:\,=m_\chi^2:\chi^2:$, the total tensor
takes the regular form following from Eq.~\eqref{eq:bosonized-action},
\begin{align}
T^{\mu\nu}
=
:\partial^\mu\chi\,\partial^\nu\chi
-\frac12\eta^{\mu\nu}
\left[
\partial_\alpha\chi\,\partial^\alpha\chi
-m_\chi^2\chi^2
\right]:\,,
\label{eq:stress-dictionary}
\end{align}
where the mass term is supplied by the
electric energy. In the $\chi$ representation the stress tensor is therefore
quadratic in the boson, and the intermediate states of its vacuum correlator are the two-$\chi$ states, in
contrast to the single-boson pole of Eq.~\eqref{eq:current-kernel}. The stress channel is thus described by a pair of Schwinger bosons in one bosonization and by a single collective scalar in the
other. It is therefore natural to ask how these two descriptions
are related, and what they reveal about the excitation content
and energy transport once the Schwinger scale is resolved.
Real-time quenches provide a way to explore this question by
probing energy transport under different perturbations and
comparing the resulting dynamics in the two pictures, as
illustrated in Fig.~\ref{fig:cartoon}.

The $\chi$ representation provides a useful reference for this comparison: at finite $g$, the free massive-$\chi$ theory determines the stress-energy tensor correlator exactly. Conservation fixes its tensor structure, while the two-particle intermediate states determine its spectral representation
\begin{align}
G_{R}^{\mu\nu,\alpha\beta}
=
P^{\mu\nu}P^{\alpha\beta}
\int_{4m_\chi^2}^{\infty}ds\,
\frac{\rho_{m_\chi}(s)}{k^2-s}\,.
\label{eq:massive-stress-kernel}
\end{align}
With relativistic one-particle normalization, the trace matrix
element is $\langle0|T^\mu_\mu|q_1,q_2\rangle=2m_\chi^2$, and
the two-body phase space of identical particles gives
\begin{align}
\rho_{m_\chi}(s)
=
\frac{m_\chi^4}
{\pi s^2\sqrt{s(s-4m_\chi^2)}}\,.
\label{eq:massive-stress-density}
\end{align}
The density vanishes below threshold and obeys the sum rule $12\pi\int_{4m_\chi^2}^{\infty}ds\,
\rho_{m_\chi}(s)
=1$. At fixed spatial momentum, the vacuum stress spectral weight
therefore has no single-particle pole and starts at the
two Schwinger boson threshold, $\omega_{\rm th}=\sqrt{k_x^2+4m_\chi^2}$. As $m_\chi\to0$, the density collapses to
$12\pi\,\rho_{m_\chi}(s)\to\delta(s)$ and
Eq.~\eqref{eq:massive-stress-kernel} reduces to
Eq.~\eqref{eq:conformal-stress-kernel}. Thus, in the conformal limit the two bosonizations give the same stress correlator, with the same normalization, the $\varphi$ pole being the massless limit of the two-$\chi$ continuum, and there is no tension between the two pictures. At finite $g$ the $\chi$ representation replaces the
pole by the two-boson continuum,
with the Schwinger mass controlling the deformation of the
conformal signal, while the finite-$g$ form of the collective
scalar description is not fixed by the anomaly. 

\section{Response to localized pulse quenches}
\label{sec:pulses}
To probe the perturbation of the stress tensor, we consider a weak pulse of an external gravitational field,
\begin{align}
\delta H_T(t)=-\frac12\int dx\,h_{00}(t,x)\,T^{00}(x)\,,
\label{eq:energy-source}
\end{align}
where $T^{00}$ is the total energy density, including the electric contribution. Then, the induced flux reads
\begin{align}
\delta\langle T^{01}(t,x)\rangle&=-\frac12\int dt'\,dx'\,G_R^{01,00}(t-t',x-x')\nn &\times h_{00}(t',x')\,.
\label{eq:stress-response}
\end{align}
In momentum space, we readily find
\begin{align}
&\delta\langle T^{01}(\omega,k_x)\rangle=-\frac12\,\omega k_x^3\,h_{00}(\omega,k_x)\notag\\
&\hspace{4cm}\times\int_{4m_\chi^2}^{\infty}ds\,\frac{\rho_{m_\chi}(s)}{k^2-s}\,,
\label{eq:massive-flux-response}
\end{align}
reducing to $-\omega k_x^3h_{00}(\omega,k_x)/(24\pi k^2)$ in the conformal limit. 

We consider a Gaussian spatial profile of width $\sigma$ and a square temporal pulse of duration $\tau_p$,
\begin{align}
h_{00}(t,x)=h_0\,e^{-x^2/(2\sigma^2)}\,\theta(t)\,\theta(\tau_p-t)\,.
\label{eq:gaussian-pulse}
\end{align}
In the conformal limit the response depends only on $x\pm t$, and in terms of the second derivative of the spatial profile, $F_\sigma(x)=\frac{d^2}{dx^2}e^{-x^2/(2\sigma^2)}$, it explicitly reads
\begin{align}
\delta\langle T^{01}(t,x)\rangle=\frac{h_0}{48\pi}\Big\{&\theta(t)\left[F_\sigma(x-t)-F_\sigma(x+t)\right]\nn
&\hspace{-3cm }-\theta(t-\tau_p)\left[F_\sigma(x-t+\tau_p)-F_\sigma(x+t-\tau_p)\right]\Big\}\,.
\label{eq:conformal-gaussian-response}
\end{align}
Switching the pulse on and off emits packets along the two light-cone directions, each with the shape of the second derivative of the source profile. At finite $g$ the lightlike kernel is replaced by the two-particle superposition in Eq.~\eqref{eq:massive-flux-response}, and the response is no longer a function of $x\pm t$. The deformation is controlled by $m_\chi$ times the three scales of the measurement --- the source width, the pulse duration and the distance to the detector --- and the conformal form is recovered when all three are small compared to $m_\chi^{-1}$, see Fig.~\ref{fig:cartoon} $(b)$.

In the conformal limit the response given by Eq.~\eqref{eq:conformal-gaussian-response} is the same whether it is carried by the scalar $\varphi$ or by a pair of Schwinger bosons, and at finite $g$ the comparison with Eq.~\eqref{eq:massive-flux-response} tests the prediction of the $\chi$ representation but does not resolve the modes that carry the flux. To resolve them we need a probe that prepares modes of definite momentum, which the current channel provides. We thus consider two weak pulses of the charge density,
\begin{align}
\delta H_J(t)=-g\sum_{i=1}^{2}\epsilon_i\int dx\,f_i(t,x)\,J^0(x)\,,
\label{eq:current-sources}
\end{align}
with supports ordered in time, the first pulse ending before the second starts, and the flux measured after both, where the $\epsilon_i$ are merely counting parameters and the term proportional to $\epsilon_1\epsilon_2$ singles out the contribution in which each pulse acts once. Then, the mixed response
\begin{align}
\langle T^{01}\rangle_{\epsilon}=\left.\frac{\partial^2\langle T^{01}\rangle}{\partial\epsilon_1\partial\epsilon_2}\right|_{\epsilon_1=\epsilon_2=0}
\label{eq:mixed-response-definition}
\end{align}
measures the causal three-point function
\begin{align}
&\langle T^{01}(t,x)\rangle_{\epsilon}=-g^2\int dt_2\,dx_2\,dt_1\,dx_1\,f_2(t_2,x_2)\,f_1(t_1,x_1)\notag\\
&\hspace{1.5cm}\times\left\langle\left[\left[T^{01}(t,x),J^0(t_2,x_2)\right],J^0(t_1,x_1)\right]\right\rangle\,.
\label{eq:retarded-tjj}
\end{align}
In the bosonized theory this response is obtained exactly. Since $J^0$ is linear in $\chi$ and the theory is free, the pulses shift the field by a classical solution, and the state after the pulses is the corresponding coherent state, with $\langle\chi\rangle=\epsilon_1\chi_1+\epsilon_2\chi_2$ and vacuum fluctuations around it, where $(\Box+m_\chi^2)\chi_i=-g\,\partial_xf_i/\sqrt{\pi}$. The flux in this state follows from the Sugawara form in Eq.~\eqref{eq:sugawara-stress}.

In $1+1$ dimensions the Maxwell tensor is proportional to the metric, so the electric field carries energy but no momentum, and the total energy flux coincides with the fermionic one, $T^{01}=\frac{\pi}{2}:\{J^0,J^1\}:$, an identity exact at finite $g$, where the interactions enter only through the dynamics of the currents. In the coherent state the normal-ordered product takes its classical value, which gives the mixed flux in terms of the first-order current responses, 
\begin{align}
\langle T^{01}\rangle_{\epsilon}=-\left[\partial_t\chi_1\,\partial_x\chi_2+\partial_t\chi_2\,\partial_x\chi_1\right],
\label{eq:mixed-flux-product}
\end{align}
so that the mixed stress signal, including its normalization, is fixed by the two linear current signals at any $g$.

The frequencies in the mixed signal depend on how the momentum is shared between the two pulses. Take both pulses of duration $\tau$, switched on at $t_1$ and $t_2$, with standing-wave profiles $f_1(t,x)=\theta(t-t_1)\,\theta(t_1+\tau-t)\cos(px)$ and $f_2(t,x)=\theta(t-t_2)\,\theta(t_2+\tau-t)\cos(qx)$, where $p>q>0$. After its pulse, each field is a standing wave at the frequency $E_p=\sqrt{p^2+m_\chi^2}$ of its mode,
\begin{align}
\chi_1(t,x)&=\frac{2g\,p}{\sqrt{\pi}E_p^2}\,\sin \left(\frac{E_p\tau}{2}\right)\,\sin(px)\,\nn 
&\times \sin\!\left(E_p\left(t-t_1-\tfrac{\tau}{2}\right)\right),
\label{eq:standing-wave-field}
\end{align}
and likewise $\chi_2$ with $p\to q$ and $t_1\to t_2$. Writing $\theta_p=E_p(t-t_1-\tau/2)$ and $\theta_q=E_q(t-t_2-\tau/2)$, the mixed flux in Eq.~\eqref{eq:mixed-flux-product}, after both pulses, reads
\begin{widetext}
  \begin{align}
\langle T^{01}\rangle_{\epsilon}=g^2\frac{pq\,\sin\frac{E_p\tau}{2}\sin\frac{E_q\tau}{2}}{\pi E_p^2E_q^2}\Big\{&\sin[(p-q)x]\big[(pE_q+qE_p)\sin(\theta_p-\theta_q)+(pE_q-qE_p)\sin(\theta_p+\theta_q)\big]\notag\\
-&\sin[(p+q)x]\big[(pE_q+qE_p)\sin(\theta_p+\theta_q)+(pE_q-qE_p)\sin(\theta_p-\theta_q)\big]\Big\}\,.
\label{eq:mixed-flux-standing-waves}
\end{align}  
\end{widetext}
The flux has Fourier components with momenta $p\pm q$, and each contains both frequencies $E_p\pm E_q$. The component with momentum $p-q$ oscillates mainly at $E_p-E_q$, and the second frequency $E_p+E_q$ enters it with the relative amplitude
\begin{align}
\frac{pE_q-qE_p}{pE_q+qE_p}&
=\frac{m_\chi^2}{4}\left(\frac{1}{q^2}-\frac{1}{p^2}\right)+O\!\left(\frac{m_\chi^4}{q^4}\right)\,,
\label{eq:sum-difference-ratio}
\end{align}
while the component with momentum $p+q$ oscillates mainly at $E_p+E_q$, with $E_p-E_q$ entering with the same relative amplitude. In the conformal limit the suppressed frequencies drop out, each component oscillates at the frequency equal to its momentum, and the signal propagates on the light-cone. For $p=q$ the component with zero momentum vanishes and the flux oscillates at $2E_p$ only, see Fig.~\ref{fig:cartoon} $(c)$.

\section{Numerical results}
\label{sec:numerical-setup}
\label{sec:results}

To compare the continuum predictions with the microscopic dynamics, we apply the energy-density and charge-density perturbations introduced above to the lattice Schwinger model and follow the induced energy flux using MPS methods. We discretize the theory using the Kogut--Susskind staggered fermion formulation~\cite{Kogut:1974ag} on an open chain of even $N$ sites with lattice spacing $a$. Eliminating the gauge field through Gauss's law with fluxless open boundary conditions and applying a Jordan--Wigner transformation, we obtain the dimensionless spin-$1/2$ Hamiltonian~\cite{Banks:1975gq,Hamer1997}
\begin{align}
W &= x\sum_{n=1}^{N-1}
\left(S_n^+S_{n+1}^-+S_n^-S_{n+1}^+\right)
+\sum_{\ell=1}^{N-1}L_\ell^2,
\notag\\
L_\ell &= \frac{E_\ell}{g}
=\sum_{n=1}^{\ell}\left(S_n^z+\frac{(-1)^n}{2}\right),
\label{eq:setup-hamiltonian}
\end{align}
where $S_n^z=\sigma_n^z/2$ and $S_n^\pm=(\sigma_n^x\pm i\sigma_n^y)/2$ are the spin operators, $L_\ell$ is the electric flux on link $\ell$, and $x=(ga)^{-2}$. The physical Hamiltonian is $H=(g^2a/2)W$. We denote the chain length by $L=Na$ and measure positions relative to its center, $r_n=a(n-n_c)$, with $n_c=(N+1)/2$. The energy density and flux are represented on the staggered lattice as~\cite{Janik:2025bbz,Shao:2025obi}
\begin{align}
\frac{T_n^{00}}{g^2}
&=
\frac{x}{2}
\left(S_n^+S_{n+1}^-+S_n^-S_{n+1}^+\right)
+\frac{L_n^2}{2},
\notag\\
\frac{T_n^{01}}{g^2}
&=
-\frac{ix}{4}
\left[
S_n^+(2S_{n+1}^z)S_{n+2}^-
-
S_n^-(2S_{n+1}^z)S_{n+2}^+
\right],
\label{eq:setup-stress}
\end{align}
where the energy density is centered at $r_n+a/2$ and includes the electric field contribution, while the flux is centered at $r_{n+1}$ and has no separate Maxwell contribution. We consider vacuum subtracted observables throughout, denoting $\tilde{O}=O-\langle O\rangle_{\mathrm{vac}}$. We prepare the vacuum state using the density matrix renormalization group (DMRG) algorithm~\cite{White:1992zz,Schollwoeck2011} and perform real-time evolution using the time-dependent variational principle (TDVP)~\cite{Haegeman:2011zz,Haegeman2016}, both implemented in the \texttt{ITensor}~\cite{ITensor2022} MPS package. The maximum MPS bond dimensions are 800 for the stress-source simulations and 400 for the current-source simulations, in both vacuum preparation and time evolution. Neither limit was reached at the chosen numerical tolerance. 

For the perturbation described in Eq.~\eqref{eq:energy-source}, we time evolve with the lattice Hamiltonian $W_h(t)=W-\sum_n h_{00}(t,r_n)T_n^{00}/g^2$, from the ground state of $W$, using the Gaussian pulse of Eq.~\eqref{eq:gaussian-pulse} and extract the properties of the corresponding states. To reduce staggered lattice effects, we average neighboring flux operators, $T_{{\rm pair},p}^{01}=(T_{2p-1}^{01}+T_{2p}^{01})/2$, at detector positions $R_p=a(2p+1/2-n_c)$. We examine the linear response by evolving with opposite source amplitudes $\pm h_0$, choosing $h_0$ finite but numerically small, and considering
\begin{align}
\mathcal{R}(t,R_p)
=
\frac{(g\sigma)^2}{2h_0}
\left[
\langle \tilde{T}_{{\rm pair},p}^{01}/g^2\rangle_{+h_0}
-
\langle \tilde{T}_{{\rm pair},p}^{01}/g^2\rangle_{-h_0}
\right].
\label{eq:setup-linear-response}
\end{align}
Combining detectors at opposite positions, we obtain the outgoing response
\begin{align}
\mathcal{R}_{\rm out}(t,R)
=
\frac{\mathcal{R}(t,R)
-\mathcal{R}(t,-R)}{2},
\label{eq:setup-outgoing-response}
\end{align}
with $R>0$. This combination selects the outward flux and cancels the leading effect of the displacement between the site-centered source and bond-centered energy density. We first examine the energy-flux response at finite gauge coupling by refining the lattice at fixed physical parameters. We set $gL=16$, $g\sigma=0.5$, and $g\tau_p=0.8$, and use three lattice resolutions, $(N,x)=(128,64),(192,144),(256,256)$, with detectors at $gR=1.5,2,2.5,3$. The temporal discretization is refined together with the lattice spacing.

To compare the results across lattice resolutions, we consider the accumulated outgoing flux $I(t,R)=\int_0^t dt'\,\mathcal{R}_{\rm out}(t',R)$ and extrapolate it linearly in $(ag)^2$ at fixed $gR$ and $gu$, with $u=t-R$, using all three lattices. The continuum predictions are evaluated with the same source profile and normalization, without fitted amplitudes or time shifts.

\begin{figure*}[!tp]
\centering
\includegraphics[width=\textwidth]
{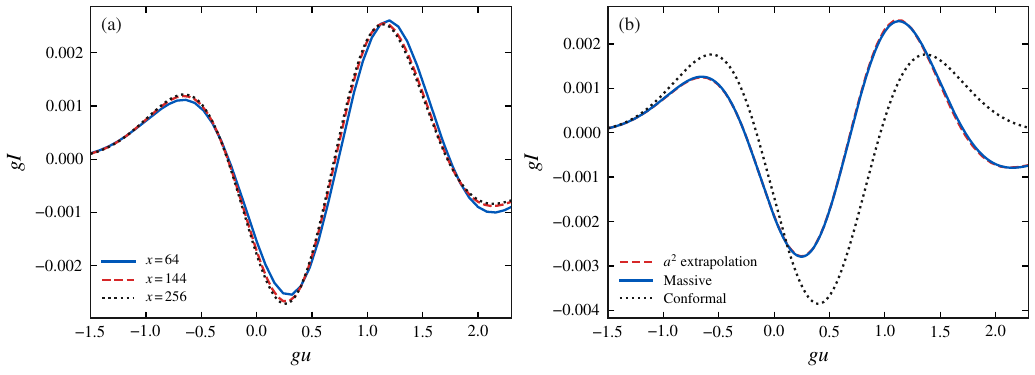}
\caption{Accumulated outgoing stress response $gI$ at $gR=2$,
with $gL=16$, $g\sigma=0.5$, and $g\tau_p=0.8$.
(a) The three lattice resolutions $x=64,144,256$.
(b) The $a^2$ extrapolation using all three lattices, compared with
the massive and conformal predictions of
Eqs.~\eqref{eq:massive-flux-response} and
\eqref{eq:conformal-gaussian-response}.
Both panels use retarded time $u=t-R$.}
\label{fig:results-continuum}
\end{figure*}

The accumulated outgoing flux at $gR=2$ is shown in Fig.~\ref{fig:results-continuum} for the three lattice resolutions, together with the continuum extrapolation. As the lattice spacing decreases, the numerical response approaches the massive two-boson prediction, while remaining substantially different from the conformal result. The extrapolated response agrees with the massive prediction within a few percent across the detector distances $gR=1.5$--$3$, whereas the deviation from the conformal result increases with distance. We perform a fit linear in $ag$ to quantify the deviations, which yields larger deviations from the massive prediction than the $(ag)^2$ extrapolation, although both favor the massive two-boson response over the conformal result. 

\begin{figure}[h!]
\centering
\includegraphics[width=\columnwidth]
{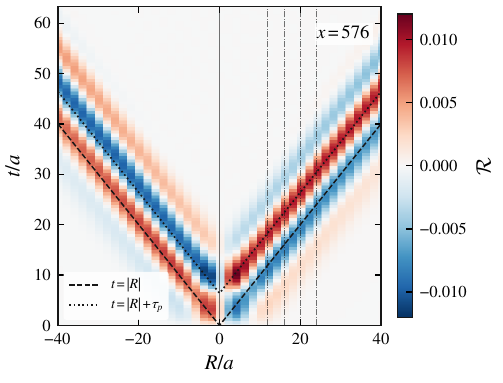}
\caption{Stress-source geometry at $N=144$, $x=576$,
$\sigma/a=4$, $\tau_p/a=6.4$, and amplitudes $\pm0.05$.
Color shows the pair-averaged $\mathcal R$ before
odd projection. Vertical guides mark the nominal center and
right detectors at $R/a=12,16,20,24$. Oblique guides are
reference rays $t=|R|$ and $t=|R|+\tau_p$ from that center.
The Gaussian source has spatial tails and an effective center
at $R=a/2$.}
\label{fig:setup-stress-geometry}
\end{figure}

\begin{figure*}[!tp]
\centering
\includegraphics[width=\textwidth]
{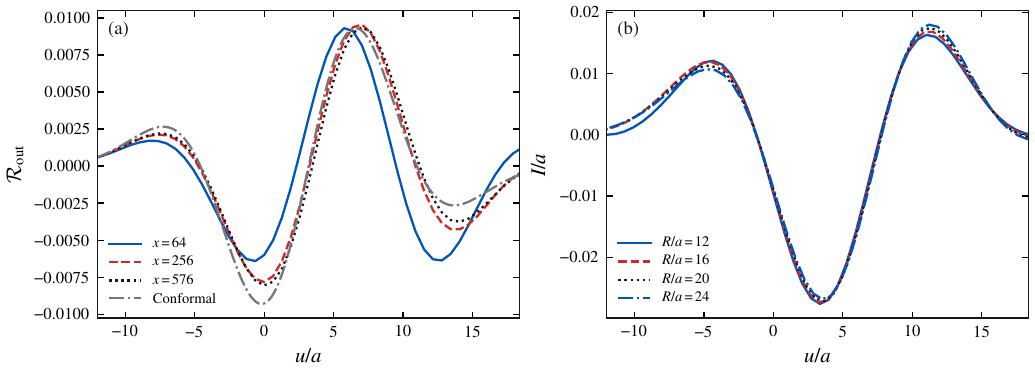}
\caption{Approach to the conformal stress response at fixed lattice
geometry. (a) $\mathcal R_{\rm out}$ at $R/a=16$ for
$x=64,256,576$, compared with the conformal response of
Eq.~\eqref{eq:conformal-gaussian-response}, averaged over the same
detector pair. (b) The accumulated signed flux $I/a$ at $x=576$
for $R/a=12,16,20,24$. Both panels use retarded time $u=t-R$.}
\label{fig:results-smallg}
\end{figure*}

To examine the approach to the conformal limit, we decrease the gauge coupling at fixed lattice spacing and source geometry. We consider $x=64,\,256,\,576$ on a lattice with $N=144$, using $\sigma/a=4$ and $\tau_p/a=6.4$. The outgoing flux is measured at $R/a=12,\,16,\,20,\,24$, with the source and detector geometry illustrated in Fig.~\ref{fig:setup-stress-geometry}. The outgoing energy flux at $R/a=16$ is compared with the conformal prediction of Eq.~\eqref{eq:conformal-gaussian-response} in Fig.~\ref{fig:results-smallg} $(a)$. As the coupling decreases, the numerical response approaches the conformal waveform, with the relative deviation decreasing for larger $x$. At $x=576$, the accumulated outgoing flux is shown in Fig.~\ref{fig:results-smallg} $(b)$ for four detector distances, $R/a=12,\,16,\,20,\,24$. The curves nearly overlap when expressed in terms of retarded time $u$, indicating approximately lightlike propagation despite the remaining deviations from the conformal waveform.

Turning to the mixed current-current-stress response, we implement the charge-density perturbations of Eq.~\eqref{eq:current-sources} on the lattice. Writing $f_i(t,r)=p_i(t)F_i(r)$, where $p_i(t)$ selects the pulse interval and $F_i(r)$ specifies its spatial profile, the lattice perturbation for independently chosen signs of $\epsilon_i$, see Eq.~\eqref{eq:current-sources}, reads
\begin{align}
\delta W_J(t)
=
-2\sqrt{x}\sum_{i=1}^{2}\epsilon_i p_i(t)
\sum_{n=1}^{N}F_i(r_n)S_n^z.
\label{eq:setup-current-source}
\end{align}
The staggered background contributes only an overall phase and is omitted. We extract the mixed response from the four sign combinations,
\begin{align}
\mathcal{T}_{n}
&=
\frac{1}{4g^2\epsilon^2}
\bigg[
\left\langle T_n^{01}\right\rangle_{++}
-\left\langle T_n^{01}\right\rangle_{+-}
-\left\langle T_n^{01}\right\rangle_{-+}
+\left\langle T_n^{01}\right\rangle_{--}
\bigg],
\label{eq:setup-mixed-difference}
\end{align}
where the subscripts correspond to choosing $\epsilon_i=\pm \epsilon$. This isolates the contribution bilinear in the two source amplitudes, with corrections of order $\epsilon_1^2+\epsilon_2^2$. For the spatial dependence of the sources, it is convenient to consider $\cos(k_jr)$ and $\sin(k_jr)$ with $k_j=\frac{2\pi j}{L}$. We take three momentum configurations, $(3,3)$, $(9,-3)$, and $(7,-1)$, where the first entry specifies the mode of the first pulse. All three have the same total momentum $k_6=12\pi/L$, see Fig.~\ref{fig:cartoon} $(c)$. To extract the energy flux at a given momentum, one may focus on
\begin{align}
\mathcal{T}_{j}(t)
=
\frac{1}{N}\sum_{n=1}^{N-2}
\mathcal{T}_n(t)e^{-ik_jr_{n+1}}.
\label{eq:setup-flux-projection}
\end{align}
We further consider $\text{Im}\,\mathcal{T}_j(t)$ and focus on $j=6$, corresponding to the total momentum shared by the three configurations.

\begin{figure*}[!tp]
\centering
\includegraphics[width=\textwidth]
{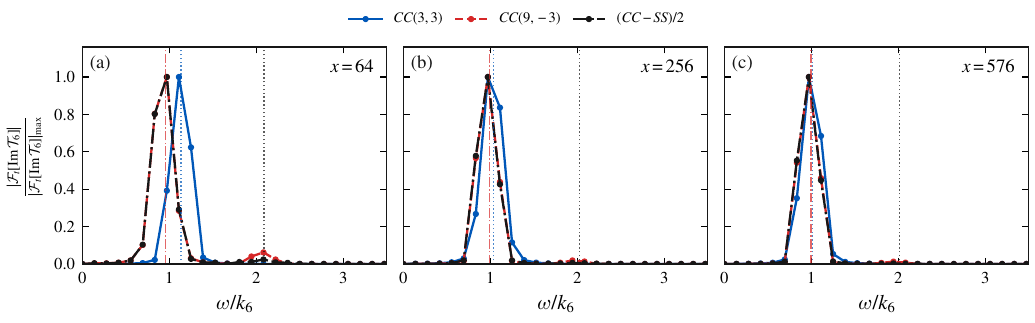}
\caption{Temporal Fourier amplitudes of
$\text{Im}\mathcal T_6$ for equal-sharing $(3,3)$
and opposite-sharing $(9,-3)$ cosine--cosine ($CC$) sources,
and the half-difference $(CC-SS)/2$ for $(9,-3)$,
where $SS$ denotes sine--sine sources. Panels (a)--(c) show $x=64,256,576$ at $N=144$.
Here $\mathcal F_t$ denotes the Hann-windowed temporal Fourier
transform. Each spectrum is divided by its maximum magnitude
over positive-frequency bins, denoted by the subscript ``max''.
Vertical guides mark the continuum frequencies $2E_3$ and $E_9\pm E_3$.}
\label{fig:results-tjj-spectra}
\end{figure*}

We first examine the coupling dependence, comparing the $(3,3)$ and $(9,-3)$ configurations at $N=144$ and $x=64,256,576$, with fixed source geometry and pulse timings in lattice units. 
We obtain the temporal Fourier spectrum of $\text{Im}\,\mathcal{T}_6(t)$ over the interval $t\in[t_f,t_{\max}]$, where $t_f$ marks the end of the second pulse and $t_{\max}$ the end of the numerical evolution for the given set of parameters. Denoting the Schwinger boson energy by $E_j=\sqrt{k_j^2+m_\chi^2}$, the expected frequencies are $2E_3$ for $(3,3)$ and $E_9\pm E_3$ for $(9,-3)$. The resulting spectra, shown in Fig.~\ref{fig:results-tjj-spectra}, exhibit distinct dominant frequencies for the two momentum configurations. At finite coupling, the equal-sharing response peaks above the conformal value $\omega=12\pi/L$, while the opposite-sharing response peaks below it, consistent with the bosonized predictions. As the coupling decreases, both frequencies approach $\omega=12\pi/L$, as expected in the conformal limit.

\begin{figure*}[!tp]
\centering
\includegraphics[width=\textwidth]
{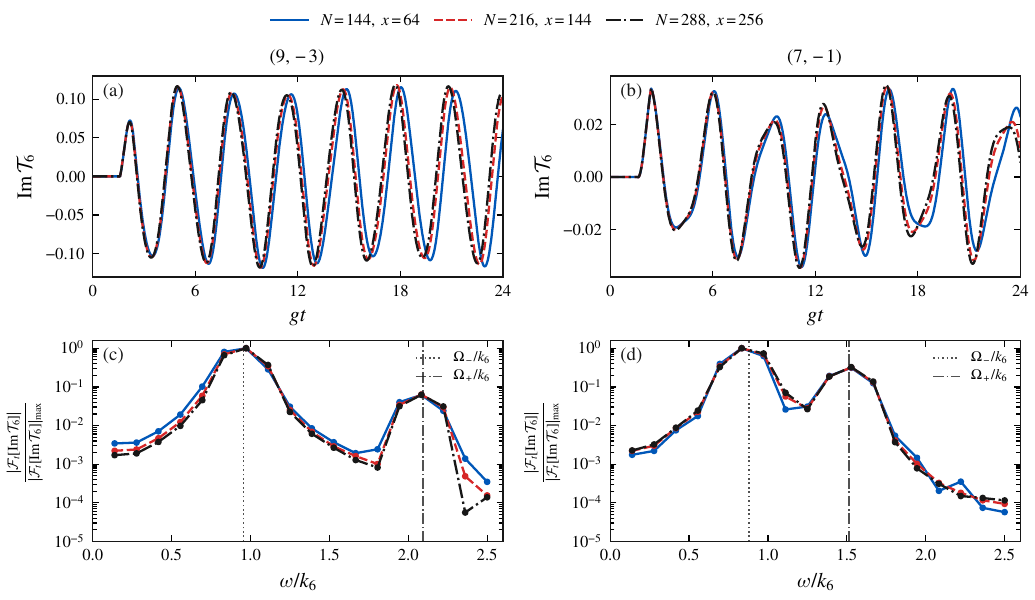} 
\caption{Matched-resolution mixed response at $gL=18$ for
$(9,-3)$ (left) and $(7,-1)$ (right), using cosine--cosine sources.
(a),(b) The imaginary component $\text{Im}\mathcal T_6(t)$
at $(N,x)=(144,64),(216,144),(288,256)$.
(c),(d) Magnitudes of
$\mathcal F_t[\text{Im}\mathcal T_6]$ on a logarithmic
scale, where $\mathcal F_t$ denotes the Hann-windowed temporal
Fourier transform. Each spectrum is divided by its maximum
magnitude over positive-frequency bins, denoted by the
subscript ``max''. Vertical guides mark the continuum frequencies
$\Omega_\pm=E_9\pm E_3$ for $(9,-3)$ and
$\Omega_\pm=E_7\pm E_1$ for $(7,-1)$.}
\label{fig:results-tjj-matched}
\end{figure*}

To further test the momentum dependence at fixed physical parameters, we compare the $(9,-3)$ and $(7,-1)$ configurations at three lattice resolutions, $(N,x)=(144,64)$, $(216,144)$, and $(288,256)$, keeping $gL=18$ and the pulse timings fixed in physical units. We supplement the temporal spectra with two-frequency fits to the post-pulse response, allowing independent amplitudes and phases while fixing the sum frequency to its continuum value. The resulting energy flux and its temporal spectra are shown in Fig.~\ref{fig:results-tjj-matched}. The two configurations exhibit different characteristic frequencies, consistent with the continuum behavior, namely $E_9\pm E_3$ and $E_7\pm E_1$, respectively. In both cases, the two frequencies approach their continuum values with lattice refinement.

\section{Conclusion}
\label{sec:conclusion}

In this work, we investigated how microscopic current excitations give rise to collective energy transport in a gauge theory. The massless one-flavor Schwinger model provides a controlled setting for this question: bosonization relates the currents to a single Schwinger boson, while the stress-energy tensor probes two-boson contributions. Combining matrix product state simulations with these analytical predictions, we resolved the real-time energy flux generated by localized perturbations and examined how its propagation reflects the excitations underlying the stress response.

At finite gauge coupling, the continuum-extrapolated energy flux agrees with the massive two (Schwinger) boson prediction. The Schwinger mass produces dispersive propagation and departures from the conformal waveform that become more pronounced at larger propagation distances. As the coupling decreases, the response approaches the conformal stress kernel and approximately lightlike propagation. These results connect the observed transport of energy to its microscopic spectral content: the conformal response admits the collective-scalar representation encoded by the Polyakov action, while its finite-coupling deformation is captured by the propagation of massive boson pairs.

The mixed current-current-stress response tests this connection more directly. Applying two ordered charge-density perturbations and varying their momentum sharing at fixed total momentum, we find characteristic oscillation frequencies and relative amplitudes consistent with the bosonized prediction. The convergence of the dominant frequencies toward a common conformal value as the coupling decreases provides an additional test of how current excitations combine to generate the stress response. 

More broadly, our results demonstrate how real-time measurements of energy flux, supported by controlled analytical calculations, can identify the excitations responsible for energy transport in a gauge theory. Here, the collective stress response can be traced explicitly to the underlying bosonized current dynamics, and does not require a hydrodynamic or thermal description as often found in QCD and other higher dimensional theories. This solvable benchmark provides a basis for extending the same observables to such theories, where the relation between microscopic excitations, collective modes, and energy transport is less accessible analytically. Such extensions could help clarify how gauge interactions reorganize the carriers of energy and shape the emergence of collective behavior.

\section*{Acknowledgments}
This material is based upon work supported by the U.S. Department of Energy, Office of Science, Office of Nuclear Physics through Contract No.~DE-SC0012704.
The work of AVS is supported by the Spanish Ministry of Science, Innovation and Universities through grant PID2025-174203NB-I00 (MICIU/AEI/10.13039/501100011033), by Fundação para a Ciência e a Tecnologia (FCT) through grants 2022.06565.CEECIND and 2023.15319.PEX, and by the Basque Government through grant IT1977-26. AVS also acknowledges support from Ikerbasque, Basque Foundation for Science.

\bibliographystyle{bibstyle}
\bibliography{alpsbib.bib}

@article{Cuomo:2026kmy,
    author = "Cuomo, Gabriel and Dempsey, Ross and Katsevich, Andrei and Klebanov, Igor R. and Kochergin, Ilia V. and Pufu, Silviu S. and S{\o}gaard, Benjamin T.",
    title = "{The two-flavor Schwinger model at 50: Solving Coleman's puzzles}",
    eprint = "2605.08042",
    archivePrefix = "arXiv",
    primaryClass = "hep-th",
    reportNumber = "PUPT-2662, MIT-CTP/6036",
    month = "5",
    year = "2026"
}

@article{Coleman:1975pw,
    author = "Coleman, Sidney R. and Jackiw, R. and Susskind, Leonard",
    title = "{Charge Shielding and Quark Confinement in the Massive Schwinger Model}",
    reportNumber = "MIT-CTP-470",
    doi = "10.1016/0003-4916(75)90212-2",
    journal = "Annals Phys.",
    volume = "93",
    pages = "267",
    year = "1975"
}

@article{Gepner:1984au,
    author = "Gepner, Doron",
    title = "{Nonabelian Bosonization and Multiflavor {QED} and {QCD} in Two-dimensions}",
    reportNumber = "WIS-84/39-PH",
    doi = "10.1016/0550-3213(85)90458-4",
    journal = "Nucl. Phys. B",
    volume = "252",
    pages = "481--507",
    year = "1985"
}

@article{Hetrick:1995wq,
    author = "Hetrick, J. E. and Hosotani, Y. and Iso, S.",
    title = "{The Massive multi - flavor Schwinger model}",
    eprint = "hep-th/9502113",
    archivePrefix = "arXiv",
    reportNumber = "UMN-TH-1324-95, AZPH-TH-95-1, UT-698",
    doi = "10.1016/0370-2693(95)00310-H",
    journal = "Phys. Lett. B",
    volume = "350",
    pages = "92--102",
    year = "1995"
}

@article{Busza:2018rrf,
    author = "Busza, Wit and Rajagopal, Krishna and van der Schee, Wilke",
    title = "{Heavy Ion Collisions: The Big Picture, and the Big Questions}",
    eprint = "1802.04801",
    archivePrefix = "arXiv",
    primaryClass = "hep-ph",
    doi = "10.1146/annurev-nucl-101917-020852",
    journal = "Ann. Rev. Nucl. Part. Sci.",
    volume = "68",
    pages = "339--376",
    year = "2018"
}

@article{Berges:2020fwq,
    author = "Berges, J{\"u}rgen and Heller, Michal P. and Mazeliauskas, Aleksas and Venugopalan, Raju",
    title = "{QCD thermalization: Ab initio approaches and interdisciplinary connections}",
    eprint = "2005.12299",
    archivePrefix = "arXiv",
    primaryClass = "hep-th",
    doi = "10.1103/RevModPhys.93.035003",
    journal = "Rev. Mod. Phys.",
    volume = "93",
    number = "3",
    pages = "035003",
    year = "2021"
}

@article{Witten:1983ar,
    author = "Witten, Edward",
    editor = "Stone, M.",
    title = "{Nonabelian Bosonization in Two-Dimensions}",
    reportNumber = "PRINT-83-0934 (PRINCETON)",
    doi = "10.1007/BF01215276",
    journal = "Commun. Math. Phys.",
    volume = "92",
    pages = "455--472",
    year = "1984"
}

@article{Coleman:1976uz,
    author = "Coleman, Sidney R.",
    title = "{More About the Massive Schwinger Model}",
    reportNumber = "Print-76-0357 (HARVARD)",
    doi = "10.1016/0003-4916(76)90280-3",
    journal = "Annals Phys.",
    volume = "101",
    pages = "239",
    year = "1976"
}

@article{Schwinger:1962tn,
    author = "Schwinger, Julian S.",
    editor = "Taylor, J. C.",
    title = "{Gauge Invariance and Mass}",
    doi = "10.1103/PhysRev.125.397",
    journal = "Phys. Rev.",
    volume = "125",
    pages = "397--398",
    year = "1962"
}

@article{Coleman:1974bu,
      author         = "Coleman, Sidney R.",
      title          = "{The Quantum Sine-Gordon Equation as the Massive Thirring
                        Model}",
      journal        = "Phys. Rev.",
      volume         = "D11",
      year           = "1975",
      pages          = "2088",
      doi            = "10.1103/PhysRevD.11.2088",
      reportNumber   = "Print-74-1722 (HARVARD)",
      SLACcitation   = "%%CITATION = PHRVA,D11,2088;%%"
}

@article{Schwinger:1962tp,
    author = "Schwinger, Julian S.",
    title = "{Gauge Invariance and Mass. 2.}",
    doi = "10.1103/PhysRev.128.2425",
    journal = "Phys. Rev.",
    volume = "128",
    pages = "2425--2429",
    year = "1962"
}

@article{Brown:1963nc,
    author = "Brown, L. S.",
    title = "{Gauge invariance and mass in a two-dimensional model}",
    doi = "10.1007/BF02827786",
    journal = "Nuovo Cim.",
    volume = "29",
    pages = "617--643",
    year = "1963"
}

@article{Bertlmann:2000da,
    author = "Bertlmann, R. A. and Kohlprath, E.",
    title = "{Two-dimensional gravitational anomalies, Schwinger terms and dispersion relations}",
    eprint = "hep-th/0011067",
    archivePrefix = "arXiv",
    reportNumber = "UWTHPH-1999-63",
    doi = "10.1006/aphy.2000.6110",
    journal = "Annals Phys.",
    volume = "288",
    pages = "137--163",
    year = "2001"
}

@article{Coleman:1969zi,
    author = "Coleman, Sidney R. and Gross, David J. and Jackiw, R.",
    title = "{Fermion avatars of the sugawara model}",
    doi = "10.1103/PhysRev.180.1359",
    journal = "Phys. Rev.",
    volume = "180",
    pages = "1359--1366",
    year = "1969"
}

@article{Mottola:2026emf,
    author = "Mottola, Emil",
    title = "{The Wess-Zumino Action of the Conformal Anomaly}",
    eprint = "2610.36735",
    archivePrefix = "arXiv",
    primaryClass = "hep-th",
    month = "10",
    year = "2026"
}

@article{Lowenstein:1971fc,
    author = "Lowenstein, J. H. and Swieca, J. A.",
    title = "{Quantum electrodynamics in two-dimensions}",
    doi = "10.1016/0003-4916(71)90246-6",
    journal = "Annals Phys.",
    volume = "68",
    pages = "172--195",
    year = "1971"
}

@article{Casher:1974vf,
    author = "Casher, A. and Kogut, John B. and Susskind, Leonard",
    title = "{Vacuum polarization and the absence of free quarks}",
    doi = "10.1103/PhysRevD.10.732",
    journal = "Phys. Rev. D",
    volume = "10",
    pages = "732--745",
    year = "1974"
}

@article{Manton:1985jm,
    author = "Manton, N. S.",
    title = "{The Schwinger Model and Its Axial Anomaly}",
    doi = "10.1016/0003-4916(85)90199-X",
    journal = "Annals Phys.",
    volume = "159",
    pages = "220--251",
    year = "1985"
}

@article{Wolf:1985zpb,
    author = "Wolf, D. and Zittartz, J.",
    title = "{Physics of the Schwinger model}",
    doi = "10.1007/BF01325389",
    journal = "Z. Phys. B",
    volume = "59",
    pages = "117--125",
    year = "1985"
}

@article{Hetrick:1988yg,
    author = "Hetrick, James E. and Hosotani, Yutaka",
    title = "{QED ON A CIRCLE}",
    reportNumber = "UMN-TH-655-88-REV, UMN-TH-655-88",
    doi = "10.1103/PhysRevD.38.2621",
    journal = "Phys. Rev. D",
    volume = "38",
    pages = "2621",
    year = "1988"
}

@article{Link:1990bc,
    author = "Link, R.",
    title = "{Eigenstates of the Schwinger model Hamiltonian}",
    doi = "10.1103/PhysRevD.42.2103",
    journal = "Phys. Rev. D",
    volume = "42",
    pages = "2103--2108",
    year = "1990"
}

@article{Sachs:1991en,
    author = "Sachs, Ivo and Wipf, Andreas",
    title = "{Finite temperature Schwinger model}",
    eprint = "1005.1822",
    archivePrefix = "arXiv",
    primaryClass = "hep-th",
    reportNumber = "ETH-TH-91-15",
    journal = "Helv. Phys. Acta",
    volume = "65",
    pages = "652--678",
    year = "1992"
}

@article{Smilga:1992hx,
    author = "Smilga, Andrei V.",
    title = "{On the fermion condensate in Schwinger model}",
    reportNumber = "BUTP-91-42-BERN",
    doi = "10.1016/0370-2693(92)90209-M",
    journal = "Phys. Lett. B",
    volume = "278",
    pages = "371--376",
    year = "1992"
}

@article{Durr:1996im,
    author = "Durr, S. and Wipf, A.",
    title = "{Finite temperature Schwinger model with chirality breaking boundary conditions}",
    eprint = "hep-th/9610241",
    archivePrefix = "arXiv",
    reportNumber = "ZU-TH-18-96, FSU-TPI-11-96",
    doi = "10.1006/aphy.1996.5664",
    journal = "Annals Phys.",
    volume = "255",
    pages = "333--361",
    year = "1997"
}

@article{Azakov:2005qn,
    author = "Azakov, Siyavush",
    title = "{The Schwinger model on a circle: Relation between Path integral and Hamiltonian approaches}",
    eprint = "hep-th/0511116",
    archivePrefix = "arXiv",
    doi = "10.1142/S0217751X06034264",
    journal = "Int. J. Mod. Phys. A",
    volume = "21",
    pages = "6593--6619",
    year = "2006"
}

@article{Blaschke:2014ioa,
    author = "Blaschke, Daniel N. and Carballo-Rubio, Ra{\'u}l and Mottola, Emil",
    title = "{Fermion Pairing and the Scalar Boson of the 2D Conformal Anomaly}",
    eprint = "1407.8523",
    archivePrefix = "arXiv",
    primaryClass = "hep-th",
    reportNumber = "LA-UR-13-29168, LA-UR-14-25252",
    doi = "10.1007/JHEP12(2014)153",
    journal = "JHEP",
    volume = "12",
    pages = "153",
    year = "2014"
}

@article{Polyakov:1981rd,
    author = "Polyakov, Alexander M.",
    editor = "Khalatnikov, I. M. and Mineev, V. P.",
    title = "{Quantum Geometry of Bosonic Strings}",
    reportNumber = "Print-81-0351 (LANDAU INST)",
    doi = "10.1016/0370-2693(81)90743-7",
    journal = "Phys. Lett. B",
    volume = "103",
    pages = "207--210",
    year = "1981"
}

@article{Sugawara:1967rw,
    author = "Sugawara, Hirotaka",
    title = "{A Field theory of currents}",
    doi = "10.1103/PhysRev.170.1659",
    journal = "Phys. Rev.",
    volume = "170",
    pages = "1659--1662",
    year = "1968"
}

@article{Sommerfield:1968pk,
    author = "Sommerfield, Charles M.",
    title = "{Currents as dynamical variables}",
    doi = "10.1103/PhysRev.176.2019",
    journal = "Phys. Rev.",
    volume = "176",
    pages = "2019--2025",
    year = "1968"
}

@article{Bos:1986jt,
    author = "Bos, Michiel",
    title = "{THE FERMIONIC ENERGY MOMENTUM TENSOR IN TERMS OF CURRENTS IN AN EXTERNAL GAUGE FIELD}",
    reportNumber = "MIT-CTP-1348",
    doi = "10.1016/0370-2693(86)90711-2",
    journal = "Phys. Lett. B",
    volume = "175",
    pages = "179--181",
    year = "1986"
}

@article{Kogut:1974ag,
    author = "Kogut, John B. and Susskind, Leonard",
    title = "{Hamiltonian Formulation of Wilson's Lattice Gauge Theories}",
    reportNumber = "Print-74-1186 (CORNELL)",
    doi = "10.1103/PhysRevD.11.395",
    journal = "Phys. Rev. D",
    volume = "11",
    pages = "395--408",
    year = "1975"
}

@article{Banks:1975gq,
    author = "Banks, Tom and Susskind, Leonard and Kogut, John B.",
    title = "{Strong Coupling Calculations of Lattice Gauge Theories: (1+1)-Dimensional Exercises}",
    reportNumber = "CLNS-318",
    doi = "10.1103/PhysRevD.13.1043",
    journal = "Phys. Rev. D",
    volume = "13",
    pages = "1043",
    year = "1976"
}

@article{Hamer1997,
    author = "Hamer, C. J. and Zheng, Wei-hong and Oitmaa, J.",
    title = "{Series expansions for the massive Schwinger model in Hamiltonian lattice theory}",
    eprint = "hep-lat/9701015",
    archivePrefix = "arXiv",
    doi = "10.1103/PhysRevD.56.55",
    journal = "Phys. Rev. D",
    volume = "56",
    pages = "55--67",
    year = "1997"
}

@article{White:1992zz,
    author = "White, Steven R.",
    title = "{Density matrix formulation for quantum renormalization groups}",
    doi = "10.1103/PhysRevLett.69.2863",
    journal = "Phys. Rev. Lett.",
    volume = "69",
    pages = "2863--2866",
    year = "1992"
}

@article{Schollwoeck2011,
    author = "Schollwoeck, Ulrich",
    title = "{The density-matrix renormalization group in the age of matrix product states}",
    eprint = "1008.3477",
    archivePrefix = "arXiv",
    primaryClass = "cond-mat.str-el",
    doi = "10.1016/j.aop.2010.09.012",
    journal = "Annals Phys.",
    volume = "326",
    pages = "96--192",
    year = "2011"
}

@article{Haegeman:2011zz,
    author = "Haegeman, Jutho and Cirac, J. Ignacio and Osborne, Tobias J. and Pizorn, Iztok and Verschelde, Henri and Verstraete, Frank",
    title = "{Time-Dependent Variational Principle for Quantum Lattices}",
    eprint = "1103.0936",
    archivePrefix = "arXiv",
    primaryClass = "cond-mat.str-el",
    doi = "10.1103/PhysRevLett.107.070601",
    journal = "Phys. Rev. Lett.",
    volume = "107",
    pages = "070601",
    year = "2011"
}

@article{Haegeman2016,
    author = "Haegeman, Jutho and Lubich, Christian and Oseledets, Ivan and Vandereycken, Bart and Verstraete, Frank",
    title = "{Unifying time evolution and optimization with matrix product states}",
    eprint = "1408.5056",
    archivePrefix = "arXiv",
    primaryClass = "quant-ph",
    doi = "10.1103/PhysRevB.94.165116",
    journal = "Phys. Rev. B",
    volume = "94",
    number = "16",
    pages = "165116",
    year = "2016"
}

@article{ITensor2022,
    author = "Fishman, Matthew and White, Steven R. and Stoudenmire, E. Miles",
    title = "{The ITensor Software Library for Tensor Network Calculations}",
    eprint = "2007.14822",
    archivePrefix = "arXiv",
    primaryClass = "cs.MS",
    doi = "10.21468/SciPostPhysCodeb.4",
    journal = "SciPost Phys. Codeb.",
    volume = "2022",
    pages = "4",
    year = "2022"
}

@article{Shao:2025obi,
    author = "Shao, Haiyang and Chen, Shile and Shi, Shuzhe",
    title = "{Collective motion in the massive Schwinger model via Tensor Network}",
    eprint = "2509.10835",
    archivePrefix = "arXiv",
    primaryClass = "hep-ph",
    month = "9",
    year = "2025"
}

@article{Barata:2026aoq,
    author = "Barata, Jo{\~a}o and Li, Ying-Ying and Wang, Bo and Zhu, Hua Xing",
    title = "{Collider Detector Observables from Lattice Spin Systems}",
    eprint = "2609.17664",
    archivePrefix = "arXiv",
    primaryClass = "hep-ph",
    reportNumber = "CERN-TH-2026-216",
    month = "9",
    year = "2026"
}

@article{Buyens:2013yza,
    author = "Buyens, Boye and Haegeman, Jutho and Van Acoleyen, Karel and Verschelde, Henri and Verstraete, Frank",
    title = "{Matrix product states for gauge field theories}",
    eprint = "1312.6654",
    archivePrefix = "arXiv",
    primaryClass = "hep-lat",
    doi = "10.1103/PhysRevLett.113.091601",
    journal = "Phys. Rev. Lett.",
    volume = "113",
    pages = "091601",
    year = "2014"
}

@article{Pichler:2015yqa,
    author = "Pichler, T. and Dalmonte, M. and Rico, E. and Zoller, P. and Montangero, S.",
    title = "{Real-time Dynamics in U(1) Lattice Gauge Theories with Tensor Networks}",
    eprint = "1505.04440",
    archivePrefix = "arXiv",
    primaryClass = "cond-mat.quant-gas",
    reportNumber = "INT-PUB-15-013, INT-PUB-15-013",
    doi = "10.1103/PhysRevX.6.011023",
    journal = "Phys. Rev. X",
    volume = "6",
    pages = "011023",
    year = "2016"
}

@article{Buyens:2016hhu,
    author = "Buyens, Boye and Haegeman, Jutho and Hebenstreit, Florian and Verstraete, Frank and Van Acoleyen, Karel",
    title = "{Real-time simulation of the Schwinger effect with Matrix Product States}",
    eprint = "1612.00739",
    archivePrefix = "arXiv",
    primaryClass = "hep-lat",
    doi = "10.1103/PhysRevD.96.114501",
    journal = "Phys. Rev. D",
    volume = "96",
    number = "11",
    pages = "114501",
    year = "2017"
}

@article{Janik:2025bbz,
    author = "Janik, Romuald A. and Nowak, Maciej A. and Rams, Marek M. and Zahed, Ismail",
    title = "{Emergent Nonthermal Fluid from Jets in the Massive Schwinger Model Using Tensor Networks}",
    eprint = "2502.12901",
    archivePrefix = "arXiv",
    primaryClass = "hep-ph",
    doi = "10.1103/gvr2-gqys",
    journal = "Phys. Rev. Lett.",
    volume = "135",
    number = "21",
    pages = "211903",
    year = "2025"
}

@article{Florio:2025hoc,
    author = "Florio, Adrien and Frenklakh, David and Grieninger, Sebastian and Kharzeev, Dmitri E. and Palermo, Andrea and Shi, Shuzhe",
    title = "{Thermalization from quantum entanglement: Jet simulations in the massive Schwinger model}",
    eprint = "2506.14983",
    archivePrefix = "arXiv",
    primaryClass = "hep-ph",
    doi = "10.1103/sgrx-jpp9",
    journal = "Phys. Rev. D",
    volume = "112",
    number = "9",
    pages = "094502",
    year = "2025"
}

@article{Barata:2024apg,
    author = "Barata, Jo{\~a}o and Mukherjee, Swagato",
    title = "{Probing celestial energy and charge correlations through real-time quantum simulations: Insights from the Schwinger model}",
    eprint = "2409.13816",
    archivePrefix = "arXiv",
    primaryClass = "hep-ph",
    doi = "10.1103/PhysRevD.111.L031901",
    journal = "Phys. Rev. D",
    volume = "111",
    number = "3",
    pages = "L031901",
    year = "2025"
}

@article{Barata:2025jhd,
    author = "Barata, Jo{\~a}o and Frenklakh, David and Mukherjee, Swagato",
    title = "{Thermal modifications of mesons and energy-energy correlators from real-time simulations of a U(1) lattice gauge theory}",
    eprint = "2507.16890",
    archivePrefix = "arXiv",
    primaryClass = "hep-ph",
    reportNumber = "CERN-TH-2025-133",
    doi = "10.1103/x3sn-vq11",
    journal = "Phys. Rev. D",
    volume = "112",
    number = "11",
    pages = "114505",
    year = "2025"
}

@article{Rogerson:2026jjt,
    author = "Rogerson, David and Barata, Jo{\~a}o and Konik, Robert M. and Venugopalan, Raju and Roy, Ananda",
    title = "{Simulating Lattice Gauge Theories with Virtual Rishons}",
    eprint = "2603.05151",
    archivePrefix = "arXiv",
    primaryClass = "hep-th",
    reportNumber = "CERN-TH-2026-011",
    month = "3",
    year = "2026"
}

@article{Dempsey:2023gib,
    author = "Dempsey, Ross and Klebanov, Igor R. and Pufu, Silviu S. and S{\o}gaard, Benjamin T. and Zan, Bernardo",
    title = "{Phase Diagram of the Two-Flavor Schwinger Model at Zero Temperature}",
    eprint = "2305.04437",
    archivePrefix = "arXiv",
    primaryClass = "hep-th",
    reportNumber = "PUPT-2640",
    doi = "10.1103/PhysRevLett.132.031603",
    journal = "Phys. Rev. Lett.",
    volume = "132",
    number = "3",
    pages = "031603",
    year = "2024"
}

@article{Itou:2024psm,
    author = "Itou, Etsuko and Matsumoto, Akira and Tanizaki, Yuya",
    title = "{DMRG study of the theta-dependent mass spectrum in the 2-flavor Schwinger model}",
    eprint = "2407.11391",
    archivePrefix = "arXiv",
    primaryClass = "hep-lat",
    reportNumber = "YITP-24-79, RIKEN-iTHEMS-Report-24",
    doi = "10.1007/JHEP09(2024)155",
    journal = "JHEP",
    volume = "09",
    pages = "155",
    year = "2024"
}

@article{Banuls:2016gid,
    author = {Ba{\~n}uls, Mari Carmen and Cichy, Krzysztof and Cirac, J. Ignacio and Jansen, Karl and K{\"u}hn, Stefan},
    title = "{Density Induced Phase Transitions in the Schwinger Model: A Study with Matrix Product States}",
    eprint = "1611.00705",
    archivePrefix = "arXiv",
    primaryClass = "hep-lat",
    reportNumber = "DESY-16-209, DESY 16-209",
    doi = "10.1103/PhysRevLett.118.071601",
    journal = "Phys. Rev. Lett.",
    volume = "118",
    number = "7",
    pages = "071601",
    year = "2017"
}

\end{document}